\documentclass[12pt,a4paper]{article}
\usepackage[T1]{fontenc}
\usepackage{lmodern}
\usepackage[margin=25mm]{geometry}
\usepackage{amsmath,amssymb,bm,mathtools,booktabs,xcolor}
\usepackage{microtype}
\usepackage{authblk}
\usepackage{graphicx}
\usepackage[numbers,sort&compress]{natbib}
\usepackage[colorlinks=true,linkcolor=blue!45!black,citecolor=blue!45!black,urlcolor=blue!45!black]{hyperref}
\hypersetup{pdftitle={Quantum selection of torsion in 2+1 dimensional gravity},pdfauthor={Jiro Soda and Maki Takeuchi}}
\usepackage{fancyhdr}
\fancypagestyle{plain}{
  \fancyhf{}
  \fancyhead[R]{KOBE-COSMO-26-19}
  \fancyfoot[C]{\thepage}
  
}
\newcommand{\dd}{\mathrm d}
\newcommand{\ii}{\mathrm i}
\newcommand{\Tr}{\operatorname{Tr}}
\newcommand{\Dcal}{\mathcal D}
\newcommand{\Pcal}{\mathcal P}
\newcommand{\Kcal}{\mathbb K}
\newcommand{\dvol}{\dd t\,\dd^2x}
\newcommand{\lie}{\mathcal L}
\newcommand{\bfun}{\mathcal B}
\allowdisplaybreaks[2]
\begin{document}
\title{Quantum selection of torsion  and anisotropic gravitational waves  in 2+1 dimensions}
\author{Jiro Soda}
\author{Maki Takeuchi}
\affil{\small \textit{Department of Physics, Kobe University, Kobe 657-8501, Japan}}
\maketitle
\begin{abstract}
Quantum fluctuations lift the degeneracy of constant-torsion backgrounds
in $(2+1)$-dimensional gravity with area-preserving diffeomorphisms and
an independent spatial rotation connection. The coupled metric and
connection modes generate a quartic logarithm with a positive coefficient
throughout the classically stable coupling domain. For suitable
renormalized couplings, the resulting potential favors nonzero torsion.
Retaining the classical action and the leading local potential,
we establish linear stability at every nonzero spatial momentum.
An analytic coupling family exhibits a gapped metric--torsion amplitude
mode and a gapless gravitational wave carrying spatial curvature.
The latter has quadratic dispersion along the background contorsion
and linear dispersion transverse to it.
\end{abstract}

\newpage

\tableofcontents

\section{Introduction}
\label{sec:intro}

A classical gravitational theory can admit geometrically distinct
configurations with exactly the same energy. Quantum fluctuations can resolve
this degeneracy because their spectra depend on the background. The
Coleman--Weinberg mechanism illustrates how radiative corrections can introduce
a preferred scale along a classically flat direction~\cite{coleman1973}.
When the connection is an independent field, torsion provides an additional
geometric variable~\cite{hehl1976,shapiro2002} on which this mechanism can act. We ask whether
fluctuations of the metric and connection can favor nonzero torsion along a
classically flat direction and whether the resulting state supports stable
physical excitations. Both questions are necessary: a minimum of a
homogeneous potential alone does not establish the stability of the geometry.

We address these questions in a nonrelativistic gravity theory in $(2+1)$
dimensions. Anisotropic scaling provides a framework for constructing gravity
theories with weighted power-counting renormalizability~\cite{horava2009}.
Perturbative renormalizability has been established for projectable
Ho\v{r}ava gravity using gauges with regular propagators~\cite{barvinsky2016}.
Explicit one-loop calculations in $(2+1)$ dimensions have also determined
the renormalization of the cosmological term and an asymptotically free
flow of the marginal couplings~\cite{griffin2017,barvinsky2017}.
The independent connection and area-preserving gauge symmetry of the present
theory require a separate analysis of its physical modes and generated
interactions.

Area-preserving diffeomorphisms (APDs) act naturally on a spatial metric
of unit determinant~\cite{du2022}. In fractional quantum Hall applications,
APD-invariant theories describe geometric collective modes; a
Stueckelberg potential for the metric can produce a gapped chiral
excitation~\cite{du2025}. Here the radiatively generated potential acts
on the norm of an independent contorsion field. We extend unimodular
Ho\v{r}ava--Chern--Simons gravity~\cite{zelenko2026} by introducing an
independent spatial rotation connection. A Chern--Simons term supplies its
first-order time evolution, and a longitudinal contorsion stiffness supplies
a spatial restoring force. The theory then has one connection mode in
addition to the metric mode. A domain of couplings exists in which both
physical modes have positive quadratic energy.

The starting action has a classically flat direction parametrized by constant
spatial contorsion on a flat metric. The
contorsion is the difference between the independent connection and the
connection determined by the metric. Its invariant amplitude is measured by
\[
 Q=g^{ij}c_i c_j,
\]
where $g^{ij}$ is the inverse spatial metric and $c_i$ is the spatial
contorsion. Different values of $Q$ describe geometries with the same metric
but different torsion, all with zero classical energy. Their fluctuation
spectra nevertheless differ. The covariant divergence of the contorsion and
its normal component couple the background to metric and shift fluctuations.
Keeping the metric dynamical therefore allows the quantum energy to depend
on $Q$. This dependence provides a concrete mechanism for lifting a
degeneracy that the classical equations leave unresolved.

Propagating torsion and parity-odd interactions have been studied in
three-dimensional gravity~\cite{helayel2010,blagojevic2013}. Earlier work also
derived quantum effective potentials in the conformal sector of gravity with
torsion and in conformally induced gravity~\cite{elizalde1993,kim1995}.
Quantum contortion on a fixed metric has also been studied in
Lorentz-gauge gravity~\cite{kimpak2008,cho2010}. In particular, Kim and Pak
obtained a nontrivial minimum of the real part of a potential for torsional
curvature, while their constant-field approximation retains an imaginary
part~\cite{kimpak2008}.

Matter loops in four-dimensional external metric and axial-torsion
backgrounds also generate a logarithmic potential for the torsion
norm~\cite{camargo2022}. The one-loop potential in that model is unbounded
from below. In the present theory both the metric and the independent
connection fluctuate, and the classically flat family has vanishing
curvature and an arbitrary constant contorsion norm. We determine how
quantum fluctuations lift this family and analyze the stability of its
excitations in the leading local effective action.

More recently, one-loop determinants with metric--torsion mixing have been
examined in Poincar\'e gauge gravity and its unimodular
formulation~\cite{vieira2026}. Renormalization studies further show that
generated torsion operators can be redundant in particular
models~\cite{melichev2024}. These results motivate examining both the physical
fluctuation spectrum and the independence of the generated interactions.
The APD theory considered here permits an explicit calculation of the
quantum energy and the excitations about the resulting nonzero-torsion
configuration using the same two geometric modes.

We first derive the physical two-mode determinant, with the gauge and ghost
contributions cancelling explicitly. Its one-loop contribution generates a
quartic logarithm whose coefficient is strictly positive throughout the
classically stable coupling domain. After fixing the renormalized quadratic
and quartic couplings, the resulting Coleman--Weinberg potential can have a
nonzero homogeneous minimum below the torsion-free configuration. We obtain
analytic conditions for this energy ordering, for the appearance of a
barrier, and for equal energies of the two minima. Thus quantum corrections
can favor a finite torsion amplitude within the classically degenerate
family, without introducing a matter scalar to supply the order parameter.

We then determine the physical excitations by retaining the classical action and the leading local effective potential. At a nonzero
radial minimum, the potential adds a positive semidefinite quadratic form to
the reduced Hamiltonian. Including the mixing between the metric and
contorsion, we prove that this Hamiltonian is positive definite at every
nonzero spatial momentum in the stated coupling domain. The minimum is
therefore linearly stable against all such perturbations. For an explicit
analytic family, the spectrum contains a gapped amplitude mode mixing metric
and torsion fluctuations, together with a gapless mode with quadratic
dispersion parallel to the background contorsion
and linear dispersion perpendicular to it. The gap is set jointly by the
potential curvature, the background torsion, and the metric kinetic
coefficient. Homogeneous flat directions remain. This stability result
applies to the stated local-potential approximation; a complete one-loop
analysis would also require momentum-dependent corrections.

The same calculation identifies an interaction that must be included in the
quantum theory. The generated $Q^2$ term is nonzero on the classical solution
family and cannot be removed by a regular local field redefinition. The
action without a torsion potential is therefore not closed under
renormalization. The calculation fixes the logarithmic coefficient and the leading source
for the quartic running. The finite quartic coupling requires a separate
renormalization condition, and the selected amplitude depends on this input.
Once these inputs are specified, the effective potential and the geometric
kinetic terms determine the preferred amplitude and its physical excitations.

Section~\ref{sec:model} defines the theory and its classical backgrounds.
Section~\ref{sec:hessian} derives the physical determinant, and
Sec.~\ref{sec:finitepotential} gives the one-loop potential and its
renormalization. Sections~\ref{sec:vacua} and \ref{sec:linear_stability} determine
the homogeneous extrema and their linear excitations, respectively.
Section~\ref{sec:discussion} discusses the physical implications and the
scope of the approximation.

\section{Geometry, action, and the classical flat direction}
\label{sec:model}
We consider a (2+1)-dimensional extension of unimodular
Ho\v{r}ava--Chern--Simons (UHCS) gravity \cite{du2022} with an independent
spatial rotation connection. The theory has a preferred time foliation and
is invariant under area-preserving diffeomorphisms (APDs). We first introduce
the ADM variables and APD symmetry, and then define the independent connection.

Spacetime coordinates are $x^\mu=(t,x,y)$, with spatial indices $i,j=x,y$
and frame indices $a,b=1,2$. Repeated indices are summed, and we set
$\hbar=1$.

\subsection{ADM decomposition and unimodular geometry}
The ADM decomposition foliates spacetime by constant-time spatial slices
$\Sigma_t$. In two spatial dimensions, the line element can be written
kinematically as
\begin{equation}
 \dd s^2=-\mathcal N^2\dd t^2
  +g_{ij}(\dd x^i+N^i\dd t)(\dd x^j+N^j\dd t),
 \label{eq:admmetric}
\end{equation}
where $\mathcal N$ is the lapse, $N^i$ is the shift, and the positive-definite
$g_{ij}$ is the induced metric on $\Sigma_t$. The lapse relates
coordinate-time separation to proper-time separation along the unit normal,
while the shift describes how the spatial coordinates move between neighboring
slices. With signature $(-,+,+)$, the future-directed unit normal is
$n_\mu=(-\mathcal N,0,0)$ and $n^\mu=\mathcal N^{-1}(1,-N^i)$, satisfying
$n_\mu n^\mu=-1$. We write $N_i=g_{ij}N^j$. The extrinsic curvature of a
spatial slice is
\begin{equation}
 K_{ij}=\frac{1}{2\mathcal N}
 \bigl(\dot g_{ij}-\nabla_iN_j-\nabla_jN_i\bigr)
 =\frac{1}{2\mathcal N}
 \bigl(\dot g_{ij}-(\lie_N g)_{ij}\bigr),
 \label{eq:admgeneralK}
\end{equation}
where a dot denotes $\partial_t$, $\nabla_i$ is the Levi--Civita
covariant derivative of $g_{ij}$, and $\lie_N$ denotes the Lie derivative
along $N^i$. In particular,
$(\lie_Ng)_{ij}=N^k\partial_kg_{ij}+g_{ik}\partial_jN^k+g_{jk}\partial_iN^k$.
In the present model, the lapse is fixed and the spatial metric is unimodular:
\begin{equation}
 \mathcal N=1,\qquad \det g=1.
 \label{eq:unimodular}
\end{equation}

\subsection{Area-preserving diffeomorphisms}
As the gauge symmetry, we consider the group of area-preserving
diffeomorphisms (APDs). An infinitesimal APD is generated by a spatial
vector field $\xi^i(t,\bm x)$ satisfying
\begin{equation}
 \partial_i\xi^i=0.
 \label{eq:apddiv}
\end{equation}
The divergence-free condition ensures that APDs preserve the unimodular
constraint. Locally, such a vector field can be expressed through a scalar
parameter $\zeta(t,\bm x)$ as
\begin{equation}
 \xi^i=\epsilon^{ij}\partial_j\zeta,\qquad \epsilon^{xy}=1.
 \label{eq:apdgenerator}
\end{equation}
Here $\epsilon^{ij}$ is the antisymmetric symbol. In two spatial dimensions,
we parametrize the divergence-free shift by a scalar $A_0$,
\begin{equation}
 N^i=-\epsilon^{ij}\partial_jA_0.
 \label{eq:apdshift}
\end{equation}
The APD transformations are
\begin{equation}
 \begin{aligned}
 \delta_\zeta g_{ij}&=-(\lie_\xi g)_{ij},\\
 \delta_\zeta A_0&=\dot\zeta-\{A_0,\zeta\},\qquad
 \{F_1,F_2\} =\epsilon^{ij}\partial_iF_1\partial_jF_2.
 \end{aligned}
 \label{eq:apd}
\end{equation}
The braces define the spatial Poisson bracket. The induced shift
transformation is
\begin{equation}
 \delta_\zeta N^i=-\dot\xi^i-[\xi,N]^i,\qquad
 [\xi,N]^i=\xi^j\partial_jN^i-N^j\partial_j\xi^i.
 \label{eq:shifttransformation}
\end{equation}
As a result, $\dot g_{ij}-(\lie_N g)_{ij}$ transforms as a spatial tensor
and $\delta_\zeta K_{ij}=-(\lie_\xi K)_{ij}$. The trace of the extrinsic
curvature is
\begin{equation}
 K^i{}_i=\frac12 g^{ij}\dot g_{ij}-\nabla_iN^i
 =\frac12\partial_t\log\det g-\partial_iN^i=0,
 \label{eq:tracelessK}
\end{equation}
where the last equality uses $\det g=1$ and the divergence-free shift.
Thus APD symmetry and unimodularity naturally select a traceless extrinsic
curvature. These geometric conventions follow Ref.~\cite{du2022}.

\subsection{Spatial rotation connection and contorsion}
An independent connection allows torsion to characterize geometry in
addition to the metric~\cite{hehl1976,shapiro2002}. We implement this
construction for local spatial rotations on each preferred time slice.
We introduce a spatial coframe $e^a{}_i$ satisfying
\begin{equation}
 g_{ij}=\delta_{ab}e^a{}_ie^b{}_j,\qquad \epsilon^{12}=1,
 \label{eq:coframe}
\end{equation}
where $\delta_{ab}$ is the Euclidean frame metric. The spatial metric is
invariant under local $SO(2)$ rotations of the coframe. A rotation connection
is therefore needed to compare local frames at different points.

In conventional torsion-free geometry, the spatial rotation connection
$\bar\omega_i$ is determined by the coframe through
\begin{equation}
 \nabla_i e^a{}_j+\epsilon^a{}_b\bar\omega_i e^b{}_j=0.
 \label{eq:cartan}
\end{equation}
Solving this condition gives
\begin{equation}
 \bar\omega_i=\frac12\epsilon^{ab}e^{aj}\nabla_i e^b{}_j,
 \qquad e^{aj}=g^{jk}e^a{}_k.
 \label{eq:spatialspin}
\end{equation}
The temporal component describes the rotation of the local frame along the
preferred foliation. In the UHCS formulation, it is defined by
\begin{equation}
 \bar\omega_0-N^i\bar\omega_i
 =\frac12\epsilon^{ab}e^{aj}
 \bigl(\dot e^b{}_j-(\lie_Ne^b)_j\bigr).
 \label{eq:normalspin}
\end{equation}
Using $N^i=-\epsilon^{ij}\partial_jA_0$, we obtain
\begin{equation}
 \bar\omega_0=\frac12\epsilon^{ab}e^{aj}\dot e^b{}_j
 -\frac12\Delta_g A_0,
 \label{eq:spin}
\end{equation}
where $\Delta_g=\nabla_i\nabla^i$. We use the curvature convention
$R=2\epsilon^{ij}\partial_i\bar\omega_j$. Thus, $\bar\omega_\mu$ is
determined by the coframe and the shift, rather than being an independent field.

In our extension, we introduce an independent spatial rotation connection
$a_\mu$. The difference between the two connections defines the contorsion,
\begin{equation}
 c_\mu=a_\mu-\bar\omega_\mu.
 \label{eq:fields}
\end{equation}
Unlike $\bar\omega_\mu$, the independent connection $a_\mu$ can fluctuate
independently of the coframe. Since both connections transform identically
under local $SO(2)$ rotations, their difference $c_\mu$ is frame invariant
and transforms as a one-form under APDs. It has no additional independent
shift gauge symmetry. The geometric meaning of contorsion becomes clear
from the spatial torsion two-form,
\begin{equation}
 T^a_\Sigma=\dd e^a+\epsilon^a{}_b a\wedge e^b
 =\epsilon^a{}_b c\wedge e^b,
 \label{eq:torsion}
\end{equation}
where $e^a=e^a{}_i\dd x^i$ and the differential forms are restricted to a
spatial slice $\Sigma$. The last equality follows from the torsion-free
condition for $\bar\omega_i$. Thus, the independent connection allows
nonzero spatial torsion, described by the contorsion $c_i$.

To construct the action, we introduce several quantities associated with the
contorsion. First, its squared spatial norm is defined as
\begin{equation}
 Q=g^{ij}c_ic_j.
 \label{eq:Q}
\end{equation}
Since $T^a{}_{ij}T_a{}^{ij}=2Q$, the interaction $Q^2$ is quartic in
spatial torsion. We also define the normal component $b=c_0-N^ic_i$,
the spatial divergence $D=\nabla_i c^i$, and the curvature of the
independent connection,
\begin{equation}
 B_a=\epsilon^{ij}\partial_i a_j
 =\epsilon^{ij}\partial_i c_j+\frac R2.
 \label{eq:invariants}
\end{equation}
Here the subscript of $B_a$ labels the connection, not a frame index.

\subsection{Action and a family of classical solutions}
We choose the Lorentzian derivative action as
\begin{equation}
 \begin{aligned}
 S_0={}&\int\dvol\Bigl[
 2fK_{ij}K^{ij}-f\alpha R^2+\frac\chi2 b^2
 -JR B_a-h_0B_a^2-\frac G2D^2\Bigr]
 +\beta\int a\wedge\dd a.
 \end{aligned}
 \label{eq:action}
\end{equation}
The couplings $f,\alpha,\chi,J,h_0,G,\beta$ are real. In particular,
$f$ controls the kinetic term of the spatial metric, while $G$ is the
coefficient of the squared spatial divergence of the contorsion,
$(\nabla_i c^i)^2$. The coefficient $\beta$ includes the normalization of
the Abelian Chern--Simons term, with $\epsilon^{0xy}=1$. Under anisotropic
rescaling $t\to s^2t$, $x\to sx$, the weighted dimensions of the
derivatives and fields are given by
\begin{equation}
 \begin{gathered}
 [\partial_i]=1,\quad [\partial_t]=2,\quad[g_{ij}]=[A_0]=0,\quad
 [a_i]=[c_i]=1,\quad [b]=2.
 \end{gathered}
 \label{eq:dimensions}
\end{equation}
All couplings in $S_0$ are dimensionless in this counting. The action $S_0$
defines the classical theory studied here. Other APD-invariant interactions
of weighted dimension at most four have zero tree-level coefficients and may
be generated by loops. Their finite matching conditions are given in
Sec.~\ref{sec:finiteinputs}. Unlike the conventional UHCS formulation,
the rotation connection is treated as an independent field. This extension
introduces additional geometric fluctuations associated with spatial
torsion, leading to an additional propagating degree of freedom.

We consider a flat spatial background with constant contorsion,
\begin{equation}
 \begin{gathered}
 g^{\rm bg}_{ij}=\delta_{ij},\qquad A_0^{\rm bg}=b^{\rm bg}=0,\qquad
 a_i^{\rm bg}=c_i^{\rm bg}=v_i,\qquad \partial_\mu v_i=0.
 \end{gathered}
 \label{eq:background}
\end{equation}
Here $v_i$ is an arbitrary constant vector with magnitude
$v=(v_iv_i)^{1/2}$. Although the spatial torsion is nonzero,
$T^a{}_{ij}T_a{}^{ij}=2v^2$, all derivative invariants in $S_0$ vanish
on this background. In particular, $R=B_a=D=b=K_{ij}=0$, and the
Chern--Simons variation vanishes because $\dd a=0$.
Consequently, the classical equations of motion are satisfied for any
constant $v_i$. Thus, the theory admits a continuous family of classical
solutions with nonzero torsion, along which the classical potential vanishes,
\begin{equation}
 V_{\rm cl}(v)=0.
 \label{eq:classicalflat}
\end{equation}

\section{Quadratic fluctuations and the physical determinant}
\label{sec:hessian}
\subsection{Quadratic action and gauge symmetry}
We construct the quadratic action on the classical backgrounds. 
For each Fourier mode, we choose the $x$-axis
along the momentum, $\bm q=(q,0)$ with $q>0$.
 The background components parallel and perpendicular to this momentum are $v_L=v_x$ and $v_T=v_y$. 
Parametrize the fluctuations by
\begin{equation}
 \begin{gathered}
 g=e^h,\qquad h=\begin{pmatrix}u&w\\w&-u\end{pmatrix},\qquad
 a_x=v_L+p,\qquad a_y=v_T+s.
 \end{gathered}
 \label{eq:fluctuations}
\end{equation}
The trace-free matrix $h$ contains the metric fluctuations $u,w$, while $p,s$ are the connection fluctuations. The symmetric coframe $e=\exp(h/2)$ fixes the internal frame rotation. Eq.\eqref{eq:spin} gives
\begin{equation}
 \bar\omega_x^{(1)}=-\frac12w',\qquad
 \bar\omega_y^{(1)}=\frac12u',\qquad
 \bar\omega_0^{(1)}=-\frac12 A_0'',
 \label{eq:linearspin}
\end{equation}
where $'$ denotes $\partial_x$, a superscript $(1)$ denotes terms linear in
the fluctuations.
We also obtain
\begin{equation}
 \begin{gathered}
 R^{(1)}=u'',\qquad B_a^{(1)}=s',\qquad
 D^{(1)}=p'+\frac12w''-v_Lu'-v_Tw',\\
 a_0^{(1)}=b-\frac12A_0''+v_TA_0',\qquad
 (2fK_{ij}K^{ij})^{(2)}=f\dot u^2+f(\dot w-A_0'')^2 \ .
 \end{gathered}
 \label{eq:linearinvariants}
\end{equation}
The background-dependent terms in $D^{(1)}$ follow from $\nabla_i c^i=\partial_i(g^{ij}c_j)$. These terms remain present at $J=0$.
Since the background values of all invariants
entering the quadratic derivative terms vanish,
their first-order variations suffice to construct
these terms at quadratic order.

 The quadratic Chern--Simons contribution is
\begin{equation}
 \begin{aligned}
 (S_{\rm CS})^{(2)}
 =\beta\int dt\,d^2x\Bigl[
 s\dot p-p\dot s+2bs'
 -A_0''s'+2v_TA_0's'
 \Bigr]\ ,
 \end{aligned}
 \label{eq:quadraticCS}
\end{equation}
where total derivative terms have been omitted.

To evaluate the one-loop determinant, continue to Euclidean time $\tau$:
\begin{equation}
 t=-\ii\tau,\qquad A_{0,L}=\ii A,\qquad b_L=\ii b,\qquad S_E=-\ii S_L.
 \label{eq:wick}
\end{equation}
The subscript $L$ denotes a Lorentzian quantity; $A$ and $b$ on the right-hand side are Euclidean fields. Dots in Euclidean expressions denote $\partial_\tau$. The resulting quadratic density is
\begin{equation}
 \begin{aligned}
 \mathcal L_{E,2}={}&f\dot u^2+f(\dot w-A'')^2
 +f\alpha(u'')^2+Ju''s'+h_0(s')^2+\frac\chi2b^2 \\
 &+\frac G2\left(p'+\frac12w''-v_Lu'-v_Tw'\right)^2
 -\ii\beta\Bigl(s\dot p-p\dot s+2bs'-A''s'+2v_TA's'\Bigr)\ .
 \end{aligned}
 \label{eq:fullquadratic}
\end{equation}

We collect the six fluctuations into
$\Phi=(u,w,p,s,A,b)^T$, where $T$ denotes
transpose. Before gauge fixing, the quadratic
Hessian $\Kcal_0$ is defined by
\begin{equation}
 S_{E,2}=\frac12\int\frac{\dd\nu\,\dd^2q}{(2\pi)^3}
 \Phi(-\nu,-\bm q)^T\Kcal_0(\nu,\bm q)\Phi(\nu,\bm q).
 \label{eq:kernelconvention}
\end{equation}
The bosonic quadratic form requires $\Kcal_0(-\nu,-\bm q)^T=\Kcal_0(\nu,\bm q)$. The Euclidean Chern--Simons term makes the kernel complex, so it need not be Hermitian.

Before fixing the gauge, we check the null direction generated by a linear APD. In the chosen frame the transformations are
\begin{equation}
 \begin{gathered}
 \delta w=\zeta'',\qquad \delta A=\dot\zeta,\qquad
 \delta p=v_T\zeta''-\frac12\zeta''',\qquad
 \delta u=\delta s=\delta b=0.
 \end{gathered}
 \label{eq:lineargauge}
\end{equation}
The third derivative in $\delta p$ comes from the frame rotation needed to preserve the symmetric coframe. Its $v_T$ term comes from the one-form transformation of $a_i$. 
In Fourier space, the linear APD transformations
can be written as $\delta\Phi=n\zeta$, where
\begin{equation}
 n=
 \begin{pmatrix}
 0\\
 -q^2\\
 -v_Tq^2+\ii q^3/2\\
 0\\
 \ii\nu\\
 0
 \end{pmatrix}.
\end{equation}
Gauge invariance then implies the Ward identity
\begin{equation}
 \Kcal_0 n=0.
 \label{eq:ward}
\end{equation}
Thus, $n$ is a null vector of the
gauge-unfixed Hessian. The complete kernel
is given in Appendix~\ref{app:kernel}.

\subsection{Gauge fixing and ghost cancellation}
\label{sec:gauge}
The cancellation of gauge and ghost contributions isolates the physical
one-loop determinant. Such a cancellation was also exhibited in the
quantization of projectable Ho\v{r}ava gravity in $(2+1)$
dimensions~\cite{griffin2017}. For the present APD theory, we use the
quadratic gauge-fixing action
\begin{equation}
 \begin{gathered}
 S_{\rm gf}=\frac1{2\xi}\int\dd\tau\,\dd^2x\,\mathcal F^2, \qquad
 \mathcal F=\dot A-k_g\left[(\partial_x^2-\partial_y^2)h_{xy}
                         -2\partial_x\partial_y h_{xx}\right],
 \end{gathered}
 \label{eq:gaugegeneral}
\end{equation}
where $\mathcal F$ is the gauge-fixing function and $k_g,\xi>0$ are arbitrary gauge parameters. The scalar $\xi$ is distinct from the APD vector $\xi^i$. For $\bm q=(q,0)$, the function reduces to $\mathcal F=\dot A-k_g w''$. 
Under a linear APD transformation, its
variation in Fourier space is
\begin{equation}
 \delta\mathcal F
 =-(\nu^2+k_gq^4)\zeta.
\end{equation}
The corresponding Faddeev--Popov ghost
operator is
\begin{equation}
 \mathcal M_{\rm FP}
 =\nu^2+k_gq^4\equiv D_g,
 \label{eq:ghost}
\end{equation}
where an irrelevant overall sign has been
omitted. The ghost kernel $D_g$ is independent
of the background contorsion $v_i$.

For $q\ne0$, we introduce
\begin{equation}
 P=p-v_Tw+\frac12w',\qquad
 \widehat A=A-\partial_\tau\partial_x^{-2}w.
 \label{eq:gaugeinvariants}
\end{equation}
The inverse derivative $\partial_x^{-2}$ has Fourier symbol $-1/q^2$. The five variables $(u,P,s,\widehat A,b)$ are invariant under the linear APD. 
After integration by parts, the gauge-invariant density is
\begin{equation}
 \begin{aligned}
 \mathcal L_{E,2}^{\rm inv}={}&
 f\dot u^2+f(\widehat A'')^2
 +f\alpha(u'')^2+Ju''s'+h_0(s')^2\\
 &+\frac\chi2b^2+\frac G2(P'-v_Lu')^2
 -\ii\beta\Bigl(s\dot P-P\dot s+2bs'
-\widehat A''s'+2v_T\widehat A's'\Bigr)\ .
 \end{aligned}
 \label{eq:invariantquadratic}
\end{equation}

The gauge variable $w$ appears only in the
gauge-fixing function,
\begin{equation}
 \mathcal F=\ii\nu\widehat A+\frac{D_g}{q^2}w.
 \label{eq:gftransformed}
\end{equation}
The mixing with $\widehat A$ can be removed
by a shift of $w$. The resulting Gaussian
Hessian for $w$ is
\begin{equation}
 \Kcal_w=\frac{D_g^2}{\xi q^4}.
\end{equation}

\subsection{Physical determinant and propagating modes}

The fields $b$ and $\widehat A$ have no time
derivatives in Eq.~\eqref{eq:invariantquadratic}.
Integrating out the auxiliary fields $b$
and $\widehat A$, we obtain the reduced
quadratic Lagrangian,
\begin{equation}
 \begin{aligned}
 \mathcal L_{E,2}^{\rm red}={}
 f\dot u^2+f\alpha(u'')^2
 +Ju''s'
 +\Theta(s')^2
 +\frac G2(P'-v_Lu')^2
 +\frac{\beta^2v_T^2}{f}s^2
 -\ii\beta(s\dot P-P\dot s) \ .
 \end{aligned}
 \label{eq:reducedlagrangian}
\end{equation}
Here
\begin{equation}
 H=h_0+\frac{2\beta^2}{\chi},\qquad
 \Theta=H+\frac{\beta^2}{4f}.
 \label{eq:combinations}
\end{equation}

The corresponding quadratic Hessian for
the remaining fields $(u,P,s)$ is
\begin{equation}
 \Kcal_{\rm phys}=
 \begin{pmatrix}
 2f(\nu^2+\alpha q^4)+Gv_L^2q^2
 &-Gv_Lq^2&-\ii Jq^3\\
 -Gv_Lq^2&Gq^2&-2\beta\nu\\
 \ii Jq^3&2\beta\nu&
 2\Theta q^2+2\beta^2v_T^2/f
 \end{pmatrix}.
 \label{eq:physicalkernel}
\end{equation}
The subscript ${\rm phys}$ indicates that the gauge direction and auxiliary fields have been removed. These three fields describe two canonical degrees of freedom: $u$ has a second-order time equation, while $P,s$ form a first-order pair. 

We now show that the gauge and ghost
contributions cancel.
Let $\Kcal_\xi$ denote the full six-field
Hessian including the gauge-fixing term.
Combining the Gaussian factors from
$w$, $b$, and $\widehat A$ gives
\begin{equation}
 \begin{aligned}
 \det\Kcal_\xi
 =\frac{D_g^2}{\xi q^4}\,
   \chi\,(2fq^4)\det\Kcal_{\rm phys}
 =\frac{2f\chi}{\xi}
   D_g^2\det\Kcal_{\rm phys}.
 \end{aligned}
 \label{eq:detfactor}
\end{equation}
Including the Faddeev--Popov ghost
determinant, the one-loop effective
action becomes
\begin{equation}
 \begin{aligned}
 \Gamma_1
 =\frac12\Tr\log\Kcal_\xi
   -\Tr\log D_g
 =\frac12\Tr\log\Kcal_{\rm phys}
   +\frac12\Tr\log\frac{2f\chi}{\xi}.
 \end{aligned}
 \label{eq:ghostcancel}
\end{equation}
Here $\Tr$ includes the frequency and
momentum integrals and the trace over
field components.
Since the remaining gauge and measure
factors are independent of $v_i$, they
cancel in the difference
\begin{equation}
 \begin{aligned}
 \Gamma_1[v]-\Gamma_1[0]
 =\frac12\Tr\log
 \left[
 \Kcal_{\rm phys}(v)
 \Kcal_{\rm phys}^{-1}(0)
 \right].
 \end{aligned}
 \label{eq:effectiveactiondifference}
\end{equation}
For the homogeneous background,
we define
the one-loop effective potential as
\begin{equation}
 \begin{aligned}
 U_1(v)-U_1(0)
 \equiv\frac{\Gamma_1[v]-\Gamma_1[0]}
 {\mathcal T_E A_\Sigma}
 =\frac12
 \int\frac{\dd\nu\,\dd^2q}{(2\pi)^3}
 \log\frac{
 \det\Kcal_{\rm phys}(\nu,\bm q;v)}
 {\det\Kcal_{\rm phys}(\nu,\bm q;0)},
 \end{aligned}
 \label{eq:oneploopdifference}
\end{equation}
where $\mathcal T_E$ is the Euclidean time
interval and $A_\Sigma$ is the spatial area.
The frequency integral is real after
pairing $\nu$ and $-\nu$.
The last term is independent of $v_i$
and cancels in $\Gamma_1[v]-\Gamma_1[0]$.
Thus, the background-dependent one-loop
effective action is determined entirely
by $\Kcal_{\rm phys}$ and is independent
of the gauge parameters $k_g$ and $\xi$.
This cancellation establishes gauge-parameter independence directly for
the homogeneous classical solution family considered here. More generally,
Nielsen identities describe the gauge dependence of effective potentials
and its compatibility with gauge-independent physical
quantities~\cite{nielsen1975}.


Finally, we examine the physical degrees
of freedom and their stability.
The reduced action describes two
propagating modes: $u$ has a second-order
time equation, while $P$ and $s$ form
a first-order canonical pair.
For an arbitrary constant background
contorsion $v_i$, the spatial potential
of the reduced Lorentzian action is
\begin{equation}
 \begin{aligned}
 V_2(v)={}
 \frac G2(P'-v_Lu')^2
 +f\alpha
 \left(u''+\frac{J}{2f\alpha}s'\right)^2
 +\frac{\Dcal}{4f\alpha}(s')^2
 +\frac{\beta^2v_T^2}{f}s^2,
 \end{aligned}
 \label{eq:reducedpositivity}
\end{equation}
where
\begin{equation}
 \Dcal=4f\alpha\Theta-J^2.
 \label{eq:positivecombination}
\end{equation}
We consider the coupling domain
\begin{equation}
 f,\alpha,G,\chi>0,\qquad
 \beta\ne0,\qquad \Dcal>0.
 \label{eq:domain}
\end{equation}
In this domain, $V_2(v)$ is positive
for nonzero spatial momentum, for any
constant background contorsion $v_i$.
Together with the positive metric
kinetic term and the nondegenerate
canonical bracket for $\beta\ne0$,
this establishes the linear stability
of the two propagating modes.

\section{One-loop homogeneous potential}
\label{sec:finitepotential}
In this section, We calculate the one-loop effective potential
for constant background contorsion $v_i$
using the physical Hessian $\Kcal_{\rm phys}$
derived in the previous section.

\subsection{The determinant at finite amplitude}


We first evaluate the physical determinant
at zero background contorsion.
From Eq.~\eqref{eq:physicalkernel}, we obtain
\begin{equation}
 \begin{aligned}
 \frac{\det\Kcal_{\rm phys}(\nu,\bm q;0)}
 {8f\beta^2}
 =\nu^4+t_*q^4\nu^2+p_*^2q^8
 =(\nu^2+v_+^2q^4)(\nu^2+v_-^2q^4)\ ,
 \end{aligned}
 \label{eq:zerobgdet}
\end{equation}
where
\begin{equation}
 t_*=\alpha+\frac{G\Theta}{2\beta^2},
 \qquad
 p_*^2=\frac{G\Dcal}{8f\beta^2},
 \label{eq:spectralconstants}
\end{equation}
and
\begin{equation}
 v_\pm^2=
 \frac12\left[
 t_*\pm\sqrt{t_*^2-4p_*^2}
 \right].
 \label{eq:dispersioncoeff}
\end{equation}
After continuation to real frequency,
the two physical modes obey the quadratic
dispersion relations
\begin{equation}
 E_\pm(q)=v_\pm q^2.
 \label{eq:dispersion}
\end{equation}
The coefficients $v_\pm$ are real and
positive in the domain \eqref{eq:domain},
since
\begin{equation}
 t_*^2-4p_*^2
 =\left(\alpha-\frac{G\Theta}{2\beta^2}\right)^2
 +\frac{GJ^2}{2f\beta^2}\ge0.
 \label{eq:spectralreality}
\end{equation}

On the other hand, for finite $v_i$, the determinant of Eq.~\eqref{eq:physicalkernel} becomes
\begin{equation}
 \begin{aligned}
 \frac{\det\Kcal_{\rm phys}(\nu,\bm q;v)}{8f\beta^2}
 ={}\nu^4+\left(t_*q^4+a_*v^2q^2\right)\nu^2
 +p_*^2q^8+b_*v_T^2q^6
 +\ii c_*v_Lq^5\nu \ ,
 \end{aligned}
 \label{eq:detpolynomial}
\end{equation}
where
\begin{equation}
 a_*=\frac G{2f}>0,\qquad
 b_*=\frac{G\alpha}{2f}>0,\qquad
 c_*=\frac{GJ}{2\beta f} \ .
 \label{eq:abcdef}
\end{equation}
We introduce the dimensionless variable
$x=\nu/q^2$ and write
$v_L=v\cos\theta$, $v_T=v\sin\theta$,
where $\theta$ is the angle between
$\bm v$ and $\bm q$.
The determinant then takes the form
\begin{equation}
 \frac{\det\Kcal_{\rm phys}(\nu,\bm q;v)}
 {8f\beta^2q^8}
 =\Pcal(x)+\frac{v^2}{q^2}\mathcal R(x,\theta)
 +\ii\frac{v}{q}\mathcal S(x,\theta),
 \label{eq:scaleddet}
\end{equation}
where
\begin{equation}
 \begin{aligned}
 \Pcal(x)&=x^4+t_*x^2+p_*^2
          =(x^2+v_+^2)(x^2+v_-^2)>0,\\
 \mathcal R(x,\theta)&=a_*x^2+b_*\sin^2\theta\ge0,\\
 \mathcal S(x,\theta)&=c_*x\cos\theta.
 \end{aligned}
 \label{eq:PRS}
\end{equation}
For convenience, we define
\begin{equation}
 \mathfrak a=\frac{\mathcal R}{\Pcal}\ge0,
 \qquad
 \mathfrak b=\frac{\mathcal S}{\Pcal}.
 \label{eq:finiteab}
\end{equation}
Pairing the frequencies $\nu$ and $-\nu$
makes the logarithm real:
\begin{equation}
 \begin{aligned}
 \operatorname{Re}\log
 \frac{\det\Kcal_{\rm phys}(\nu,\bm q;v)}
      {\det\Kcal_{\rm phys}(\nu,\bm q;0)}
 &=\frac12\log\left[
 \left(1+\mathfrak a\frac{v^2}{q^2}\right)^2
 +\mathfrak b^2\frac{v^2}{q^2}
 \right]\\
 &=\frac12\sum_{\sigma=\pm}
 \log\left(1+d_\sigma\frac{v^2}{q^2}\right).
 \end{aligned}
 \label{eq:reallog}
\end{equation}
Here
\begin{equation}
 d_\pm=
 \left(
 \sqrt{\mathfrak a+\frac{\mathfrak b^2}{4}}
 \pm\frac{|\mathfrak b|}{2}
 \right)^2\ge0.
 \label{eq:finiteroots}
\end{equation}
The identities
$d_++d_-=2\mathfrak a+\mathfrak b^2$
and $d_+d_-=\mathfrak a^2$
confirm the factorization.

For any function $F(x,\theta)$, we define the average
\begin{equation}
 \mathcal I[F]=\int_{-\infty}^{\infty}\frac{\dd x}{2\pi}
                \int_0^{2\pi}\frac{\dd\theta}{2\pi}F(x,\theta).
 \label{eq:finiteaverage}
\end{equation}
With a spatial momentum cutoff $\Lambda$,
the one-loop effective potential,
normalized such that $U_1^\Lambda(0)=0$,
is given by
\begin{equation}
 U_1^\Lambda(v)=\frac1{8\pi}\mathcal I\left[
 I_\Lambda(d_+v^2)+I_\Lambda(d_-v^2)\right],
 \label{eq:exactfinitepotential}
\end{equation}
where the radial momentum integral is
\begin{equation}
 \begin{aligned}
 I_\Lambda(z)
 &=\int_0^\Lambda\dd q\,q^3\log(1+z/q^2)\\
 &=\frac{\Lambda^4}{4}\log(1+z/\Lambda^2)
   +\frac{z\Lambda^2}{4}-\frac{z^2}{4}\log(1+\Lambda^2/z)
 \qquad (z\ge0).
 \end{aligned}
 \label{eq:exactradial}
\end{equation}
Here $z=d_\pm v^2$ has the dimension of momentum squared, and
$I_\Lambda(0)=0$ is understood by continuity.
To extract the ultraviolet contributions,
we expand the exact radial integral \eqref{eq:exactradial}
for $\Lambda^2\gg z$:
\begin{equation}
 \begin{aligned}
 I_\Lambda(z)={}&\frac{z\Lambda^2}{2}
 +\frac{z^2}{4}
 \left(\log\frac{z}{\Lambda^2}-\frac12\right)
 +O(z^3/\Lambda^2).
 \end{aligned}
 \label{eq:radialUV}
\end{equation}
Substituting this expansion into
Eq.~\eqref{eq:exactfinitepotential},
we obtain
\begin{equation}
 \begin{aligned}
 U_1^\Lambda(v)
 ={}&\frac{\Lambda^2v^2}{16\pi}
 \mathcal I[d_++d_-]+\frac{v^4}{32\pi}
 \mathcal I\left[
 \sum_{\sigma=\pm}d_\sigma^2
 \left(
 \log\frac{d_\sigma v^2}{\Lambda^2}
 -\frac12
 \right)\right]+O(v^6/\Lambda^2)\\
 =&\frac{\Lambda^2v^2}{16\pi}
 \mathcal I[d_++d_-]+\frac{C}{4}v^4\log\frac{v}{\Lambda}+\frac{v^4}{32\pi}
 \mathcal I\left[
 \sum_{\sigma=\pm}d_\sigma^2
 \left(\log d_\sigma-\frac12\right)
 \right]+O(v^6/\Lambda^2),
 \end{aligned}
 \label{eq:potentialUVexpanded}
\end{equation}
where
\begin{equation}
 C=\frac1{4\pi}
 \mathcal I[d_+^2+d_-^2]>0.
 \label{eq:Cdefinition}
\end{equation}
The coefficient $C$ is strictly positive
throughout the stable domain, since
$a_*>0$ and $d_\pm$ are nonzero on a
set of nonzero measure.
This remains true for $J=0$. 
The explicit analytic expression for $C$
is given in Appendix~\ref{app:integrals}.

\subsection{Renormalized effective potential and the beta function}
\label{sec:finiteinputs}

We now determine the renormalized one-loop
effective potential by removing the ultraviolet
divergences obtained in the previous subsection.
We impose the renormalization conditions
\begin{equation}
 \begin{gathered}
 U_{\rm LO}(0)=0,\qquad
 U_{\rm LO}''(0)=\rho_R,\qquad\frac{U_{\rm LO}^{(4)}(\mu)}{6}
 =\lambda_4(\mu),
 \end{gathered}
 \label{eq:derivativeren}
\end{equation}
where primes denote derivatives with respect
to $v$. Here $\rho_R$ and $\lambda_4(\mu)$
are the renormalized quadratic and quartic
couplings, respectively, and $\mu>0$ is
the reference amplitude with the dimension
of spatial momentum.
Here $U_{\mathrm{LO}}$ denotes the leading-order effective potential
in the Coleman--Weinberg power counting, which includes the
renormalized quadratic and quartic terms together with the
one-loop contribution.

These conditions give the renormalized
potential as
\begin{equation}
 \begin{aligned}
 U_{\rm LO}(v)
 &={}\frac{\rho_R}{2}v^2+\frac{\lambda_4(\mu)}4v^4+\lim_{\Lambda\to\infty}\Biggl[
 U_1^\Lambda(v)
 -\frac{v^2}{2}(U_1^\Lambda)''(0)
 -\frac{v^4}{24}
 (U_1^\Lambda)^{(4)}(\mu)
 \Biggr].\\
 &=\frac{\rho_R}{2}v^2+\frac{v^4}{4}
 \left[
 \lambda_4(\mu)
 +C\left(
 \log\frac v\mu-\frac{25}{12}
 \right)
 \right].
 \end{aligned}
 \label{eq:finiteUren}
\end{equation}
The finite quartic terms in the loop
contribution are absorbed by the
renormalization condition.
The resulting potential contains a
radiatively generated quartic logarithm
with a strictly positive coefficient
$C$ throughout the stable two-mode domain.

The ultraviolet divergences are absorbed
by including the corresponding local
potential terms in the bare action,
\begin{equation}
 \begin{gathered}
 S_{\rm pot}=-\int\dvol
 \left(
 \frac{\rho_{\rm B}}2 Q
 +\frac{\lambda_{\rm B}}4 Q^2
 \right),\qquad
 [\rho_{\rm B}]=2,\qquad
 [\lambda_{\rm B}]=0.
 \end{gathered}
 \label{eq:potential}
\end{equation}
Here the subscript ${\rm B}$ denotes bare
couplings, whose cutoff dependence is fixed
by the renormalization conditions to cancel
the ultraviolet divergences of the one-loop
potential.
In particular, the nonzero logarithmic
coefficient $C$ requires a quartic torsion
counterterm $Q^2$, which is absent from
the original derivative action $S_0$.

We now examine the renormalization-group
running of the quartic coupling.
Requiring the effective potential in
Eq.~\eqref{eq:finiteUren} to be independent
of the reference scale $\mu$, we obtain
\begin{equation}
 \begin{aligned}
 0
 =\mu\frac{\dd U_{\rm LO}}{\dd\mu}
 =\frac{v^4}{4}
 \left(
 \mu\frac{\dd\lambda_4}{\dd\mu}-C
 \right)
 +O(\hbar^2).
 \end{aligned}
\end{equation}
Thus, the one-loop contribution to the
beta function is
\begin{equation}
 \left.\bfun_{\lambda_4}\right|_0=C>0,
 \label{eq:betamain}
\end{equation}
where
$\bfun_{\lambda_4}=\mu\,\dd\lambda_4/\dd\mu$.
The subscript $0$ indicates that the
one-loop contribution is calculated from
the derivative action $S_0$, with the
additional interactions set to zero.
This is a central result of our analysis.
Since $C$ is strictly positive throughout
the stable two-mode domain, including
$J=0$, the quartic torsion coupling is
radiatively generated even if it is set
to zero at a reference scale.
Consequently, the derivative-only action
$S_0$ is not closed under renormalization.

\paragraph{Order of approximation.}
Although the bare potential $S_{\rm pot}$
is required to absorb the one-loop divergences,
its contribution to the Gaussian determinant
is beyond the present one-loop order.
Following the Coleman--Weinberg counting
\cite{andreassen2015}, we assign
\begin{equation}
 C=O(\hbar),\qquad
 \lambda_4=O(\hbar),\qquad
 \rho_R=O(\hbar v_0^2),
 \label{eq:CWcounting}
\end{equation}
where $v_0$ is the nonzero stationary amplitude
at $\rho_R=0$, determined below.

The potential contribution to the quadratic
Hessian is therefore $\Kcal_{\rm pot}=O(\hbar)$.
Its first contribution to the one-loop
determinant is
\begin{equation}
 \begin{aligned}
 \frac{\hbar}{2}
 \Tr\log(\Kcal_{\rm phys}+\Kcal_{\rm pot})
 -\frac{\hbar}{2}\Tr\log\Kcal_{\rm phys}
 =
 \frac{\hbar}{2}
 \Tr(\Kcal_{\rm phys}^{-1}\Kcal_{\rm pot})
 +\cdots
 =O(\hbar^2) \ .
 \end{aligned}
 \label{eq:potentialpowercounting}
\end{equation}
Thus, to leading one-loop order, the
effective potential is consistently
obtained from the physical Hessian of
$S_0$ and the renormalized local
potential terms.
This counting applies where the expansion
is regular and does not establish uniform
infrared control. 

\subsection{Why the quartic interaction is independent}
To test whether a field redefinition can remove the generated interaction, let $\Phi^A$ collect the classical fields, with $A$ a field label. A regular local change $\Phi^A\mapsto\Phi^A+F^A[\Phi]$ changes the action at first order by
\begin{equation}
 \delta S_0=\int\dd^3x\,
 \frac{\delta S_0}{\delta\Phi^A}F^A[\Phi]
 +\text{a boundary term}.
 \label{eq:redundant}
\end{equation}
Here $F^A$ is a local function of the fields and their derivatives, and $\dd^3x$ denotes time and the two spatial coordinates. First order in the field change suffices to test a one-loop counterterm \cite{criado2019}. On the classical family \eqref{eq:background}, the equation-of-motion term vanishes. The quartic operator instead gives
\begin{equation}
 \int\dd\tau\,\dd^2x\,Q^2
 =\mathcal T_E\mathcal A_\Sigma(v_iv_i)^2\ne0
 \quad\text{for }v\ne0,
 \label{eq:onshelltest}
\end{equation}
where $\mathcal T_E$ is the Euclidean time interval and $\mathcal A_\Sigma$ is the fixed spatial area. Periodic boundary conditions exclude a boundary contribution.

Derivative operators such as $RQ$, $(\epsilon^{ij}\partial_i c_j)Q$, and $K_{ij}c^ic^j$ vanish on the same background. The only rotational scalar quartic in one spatial vector without derivatives is $Q^2$. Its coefficient therefore cannot be absorbed into a derivative operator or an equation-of-motion term. A regular constant change of field normalization rescales the logarithmic coefficient but cannot make it vanish \cite{baldazzi2022}. The potential-free action $S_0$ consequently requires an independent quartic interaction under renormalization.

\section{Homogeneous extrema and an exact coupling family}
\label{sec:vacua}

In this section, we analyze the homogeneous
extrema of the renormalized effective potential
obtained in the previous section.
We determine the conditions under which
a nonzero contorsion background is
energetically favored and a potential
barrier develops.
We also present an explicit family of
couplings for which these results can
be obtained analytically.

\subsection{Minima and barriers}
At zero renormalized mass, the nonzero stationary amplitude is
\begin{equation}
 v_0=\mu\exp\left(\frac{11}{6}-\frac{\lambda_4(\mu)}C\right).
 \label{eq:vzero}
\end{equation}
Its scale independence follows from Eq.~\eqref{eq:betamain} at this order. For any $\rho_R$, Eq.~\eqref{eq:finiteUren} becomes
\begin{equation}
 U_{\rm LO}(v)=\frac{\rho_R}{2}v^2+
 \frac C4v^4\left(\log\frac v{v_0}-\frac14\right).
 \label{eq:finiteCW}
\end{equation}
The metric and connection fluctuations thus generate the Coleman--Weinberg form \cite{coleman1973}. Choosing $\rho_R=0$ cancels the induced mass.

We first set $\rho_R=0$. Equation~\eqref{eq:finiteCW} gives
\begin{equation}
 \begin{gathered}
 U_{\rm LO}'(v)=Cv^3\log(v/v_0),\quad
 U_{\rm LO}(v_0)-U_{\rm LO}(0)=-\frac{Cv_0^4}{16},\quad
 U_{\rm LO}''(v_0)=Cv_0^2>0 \ .
 \end{gathered}
 \label{eq:masslessminimum}
\end{equation}
The potential has a lower minimum at
$v=v_0$ than at $v=0$.
Since $U_{\rm LO}(v)<U_{\rm LO}(0)$
for $0<v<v_0$, there is no potential
barrier between them, and $v=0$
is not a local minimum.

\begin{figure}[t]
\centering
\includegraphics[width=\columnwidth]{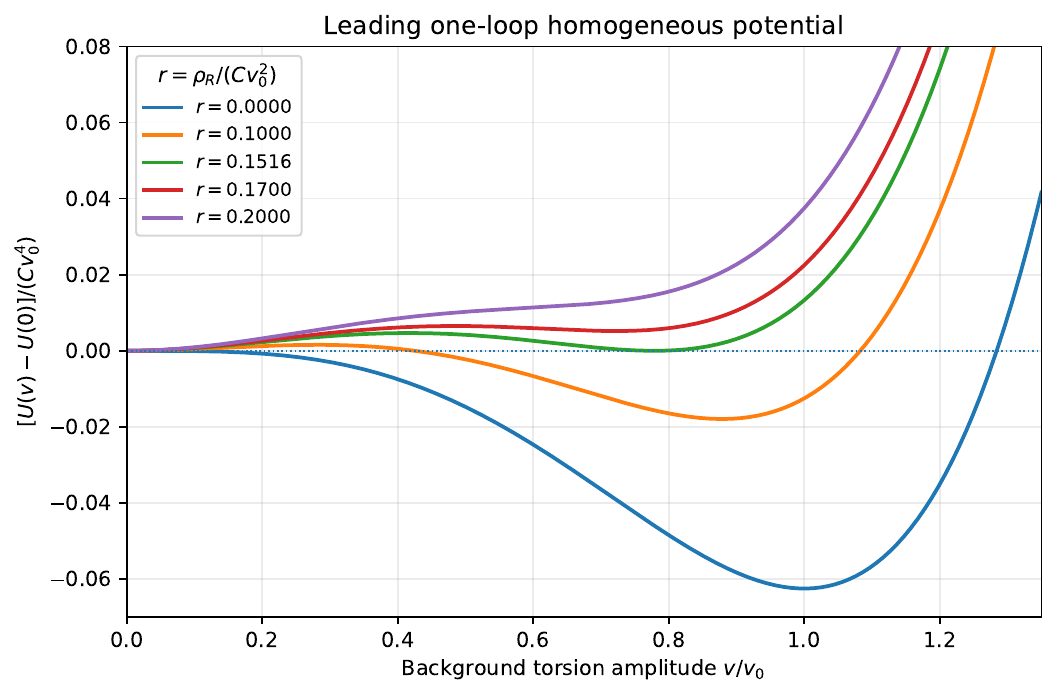}
\caption{The leading homogeneous potential $u(z)$, with $z=v/v_0$, from Eq.~\eqref{eq:dimensionlessU}. At $r=0$ the origin has no barrier. For $0<r<r_{\rm eq}$, a barrier surrounds the origin and the nonzero minimum lies below it. The minima have equal energies at $r_{\rm eq}=e^{-1/2}/4$. The barrier and nonzero minimum merge at $r_{\rm sp}=1/(2e)$. }
\label{fig:homogeneous}
\end{figure}

For a small positive renormalized mass, we define the dimensionless amplitude $z$ and mass ratio $r$ as
 \begin{eqnarray}
 z=\frac v{v_0},\qquad r=\frac{\rho_R}{Cv_0^2} \ .
 \end{eqnarray}
Then, the dimensionless potential $u(z)$ reads
\begin{equation}
 u(z)
 =\frac{U_{\rm LO}(v)-U_{\rm LO}(0)}{Cv_0^4}=\frac r2z^2+\frac{z^4}{4}\left(\log z-\frac14\right) \ .
 \label{eq:dimensionlessU}
\end{equation}
 The origin is a radial local minimum for $r>0$. The equation $u'(z)=0$ at $z>0$ gives
\begin{equation}
 r=-z^2\log z,\qquad
 u''(z)\big|_{u'=0}=z^2(1+2\log z),
 \label{eq:stationaryU}
\end{equation}
where primes on $u(z)$ denote derivatives with respect to $z$.
The function $-z^2\log z$ reaches its maximum $1/(2e)$ at $z=e^{-1/2}$. There are two positive stationary points, a barrier and a minimum, precisely when
\begin{equation}
 0<r<r_{\rm sp},\qquad r_{\rm sp}=\frac1{2e}.
 \label{eq:spinodalU}
\end{equation}
At $r=r_{\rm sp}$, the two stationary
points merge. Using the stationary
condition $r=-z^2\log z$, we obtain
\begin{equation}
 u(z)\big|_{u'=0}=-\frac{z^4}{4}\left(\log z+\frac14\right).
 \label{eq:stationaryenergyU}
\end{equation}
The nonzero minimum has the same energy as the origin at
\begin{equation}
 z_{\rm eq}=e^{-1/4},\qquad
 r_{\rm eq}=\frac{e^{-1/2}}4.
 \label{eq:coexistenceU}
\end{equation}
The nonzero minimum is lower than the
origin, with a potential barrier between
them, when
\begin{equation}
0<\rho_R<\frac{e^{-1/2}}4\,Cv_0^2. \label{eq:metastabilitycandidate}
\end{equation}
The effective potential
for different values of $r$ is shown
in Fig.~\ref{fig:homogeneous}.


The two positive stationary amplitudes can be written as
\begin{equation}
 \begin{gathered}
 z_{\rm b}=\exp\left[\frac12\mathrm W_{-1}(-2r)\right],\qquad
 z_{\rm t}=\exp\left[\frac12\mathrm W_0(-2r)\right],
 \end{gathered}
 \label{eq:lambertU}
\end{equation}
where $\mathrm W_{-1}$ and $\mathrm W_0$ are the real Lambert branches, defined by $\mathrm W(x)e^{\mathrm W(x)}=x$. The subscripts b and t label the barrier and the nonzero radial minimum, respectively.

\subsection{An exact finite-coupling family}
\label{sec:analyticfamily}
We now choose a family for which the one-loop logarithmic coefficient and the stationary amplitudes are analytic:
\begin{gather}
 J=0,\quad \alpha=\beta=1,\quad G=2,\quad \chi=4,\quad f\ge1,\quad
 H=1-\frac1{4f},\qquad h_0=\frac12-\frac1{4f} \ .
 \label{eq:analyticfamily}
\end{gather}
This family satisfies the stability conditions
in Eq.~\eqref{eq:domain}.
 Its spectral coefficients are
\begin{equation}
 \begin{gathered}
 \Theta=p_*=1,\qquad t_*=s_*=2,\qquad v_+=v_-=1,\qquad
 a_*=b_*=\frac1f,\qquad c_*=0 \ .
 \end{gathered}
 \label{eq:familyshapes}
\end{equation}
The two modes have the same quadratic dispersion at zero background, and the determinant remains regular. Its factors are
\begin{equation}
 d_+=d_-=\frac{x^2+\sin^2\theta}{f(1+x^2)^2},\qquad
 d_{\max}=\frac1f.
 \label{eq:familyd}
\end{equation}
Substituting these expressions into
Eq.~\eqref{eq:Cdefinition}, we obtain
\begin{equation}
 \begin{aligned}
 C
 =\frac1{2\pi f^2}
 \int_{-\infty}^{\infty}\frac{\dd x}{2\pi}
 \int_0^{2\pi}\frac{\dd\theta}{2\pi}
 \frac{(x^2+\sin^2\theta)^2}{(1+x^2)^4}
 =\frac{31}{512\pi f^2}>0.
 \end{aligned}
 \label{eq:familyC}
\end{equation}
This integral follows from Appendix~\ref{app:integrals}.

For a specific homogeneous minimum, we choose
\begin{equation}
 \mu=\mu_m=v_0,\qquad \lambda_4=\frac{11}{6}C,\qquad
 r=\frac{e^{-1/4}}8.
 \label{eq:analyticinputs}
\end{equation}
Since $r<r_{\rm eq}$, the nonzero minimum
is lower than the origin.
The nonzero minimum is located at
\begin{equation}
 z_{\rm t}=e^{-1/8}.
 \label{eq:analyticextrema}
\end{equation}
Let $v_{\rm t}=v_0z_{\rm t}$ and define its radial curvature by $\kappa_{\rm t}=U_{\rm LO}^{\prime\prime}(v_{\rm t})$. Then
\begin{equation}
 U_{\rm LO}(v_{\rm t})=-\frac{Cv_0^4}{32}e^{-1/2},\qquad
 \kappa_{\rm t}=\frac34Cv_0^2e^{-1/4}.
 \label{eq:analyticminimum}
\end{equation}
The quartic interaction is generated
even at $J=0$, since the constant
contorsion background still couples
to metric fluctuations.
This example shows that the leading-order
homogeneous potential can have a nonzero
minimum within the stable two-mode domain.

\section{Linear stability and dispersion relations}
\label{sec:linear_stability}

We study the linear stability and dispersion relations
of fluctuations around a nonzero-torsion minimum
using the local effective action
\begin{equation}
 \Gamma_{\mathrm{loc}}=S_0-\int dt\,d^2x\,U_{\mathrm{LO}}(\sqrt{Q}).
 \label{eq:local_effective_action}
\end{equation}
Let $v>0$ satisfy $U_{\mathrm{LO}}'(v)=0$ and
$\kappa\equiv U_{\mathrm{LO}}''(v)>0$.
The fixed lapse and spatial volume element ensure that the flat
background remains stationary.
Using the variables of Sec.~3, with $\bm q=(q,0)$,
$v_L=v_x$, $v_T=v_y$, and primes on fields denoting $\partial_x$,
we expand the effective potential to quadratic order in
fluctuations around this nonzero-torsion background.
The quadratic contribution is
\begin{equation}
 \begin{gathered}
 \Delta V_2=\frac{\kappa}{8v^2}(\delta Q)^2,\quad
 \delta Q=2v_LP+2v_Ts+(v_T^2-v_L^2)u-v_Tu'.
 \end{gathered}
 \label{eq:quadratic_potential_stability}
\end{equation}
This gauge-invariant quadratic potential introduces
mixing between metric and connection fluctuations.
Since $Q$ does not depend on the auxiliary fields
$A_0$ and $b$, their equations of motion and
elimination are unchanged.

In the coupling domain~\eqref{eq:domain}, the reduced quadratic
Hamiltonian is
\begin{equation}
 \begin{aligned}
 \mathcal H_2={}\frac{\pi_u^2}{4f}
 +\frac{G}{2}(P'-v_Lu')^2
 +f\alpha\left(u''+\frac{J}{2f\alpha}s'\right)^2
 +\frac{\mathcal D}{4f\alpha}(s')^2
 +\frac{\beta^2v_T^2}{f}s^2
 +\frac{\kappa}{8v^2}(\delta Q)^2,
 \end{aligned}
 \label{eq:hamiltonian_stability}
\end{equation}
where $\pi_u=2f\dot u$, and the dot denotes Lorentzian time
differentiation. All terms are nonnegative. At $q\ne0$, zero energy
requires $s=u=P=\pi_u=0$. The canonical pairs are $(u,\pi_u)$
and $(P,2\beta s)$. The positive Hamiltonian and nondegenerate
symplectic form therefore give real frequencies and positive excitation
energies for every propagation direction.
This proves linear stability of the
nonzero minimum within $\Gamma_{\mathrm{loc}}$.

To determine the excitation spectrum explicitly, we consider
the analytic coupling family~\eqref{eq:analyticfamily}.
We examine fluctuations propagating parallel and perpendicular
to the background contorsion.
For $\bm q=(q,0)$ with $q\neq0$, these correspond to
$(v_L,v_T)=(v,0)$ and $(0,v)$, respectively.

After eliminating the auxiliary variables, the quadratic
Lagrangians become
\begin{equation}
 \begin{aligned}
 \mathcal L_{2,\parallel}={}&
 f|\dot u|^2+\frac{|\dot P|^2}{q^2}
 -fq^4|u|^2-q^2|P-vu|^2-\frac{\kappa}{2}\left|P-\frac{v}{2}u\right|^2,\\
 \mathcal L_{2,\perp}={}&
 f|\dot u|^2+\frac{|\dot s|^2}{q^2}
 -fq^4|u|^2
 -\left(q^2+\frac{v^2}{f}\right)|s|^2-\frac{\kappa}{2}
 \left|s+\frac{v-iq}{2}u\right|^2.
 \end{aligned}
 \label{eq:reduced_dispersion}
\end{equation}
Here $\parallel$ and $\perp$ denote propagation parallel
and perpendicular to the background contorsion,
respectively.
To obtain the dispersion relations, we introduce
$\bm z_\parallel=(u,P)^T$ and
$\bm z_\perp=(u,s)^T$.
Both Lagrangians can be written as
\begin{equation}
 \mathcal L_{2,j}
 =\dot{\bm z}_j^\dagger K\dot{\bm z}_j
 -\bm z_j^\dagger V_j\bm z_j,
 \qquad
 K=\begin{pmatrix}
 f&0\\
 0&q^{-2}
 \end{pmatrix},
 \label{eq:dispersion_matrices}
\end{equation}
where $j=\parallel,\perp$.
The Hermitian potential matrices are
\begin{equation}
 \begin{aligned}
 V_\parallel&=
 \begin{pmatrix}
 fq^4+v^2q^2+\frac{\kappa v^2}{8}
 &-v(q^2+\frac{\kappa}{4})\\
 -v(q^2+\frac{\kappa}{4})
 &q^2+\frac{\kappa}{2}
 \end{pmatrix},\qquad
 V_\perp=
 \begin{pmatrix}
 fq^4+\frac{\kappa(v^2+q^2)}{8}
 &\frac{\kappa}{4}(v+iq)\\
 \frac{\kappa}{4}(v-iq)
 &q^2+\frac{v^2}{f}+\frac{\kappa}{2}
 \end{pmatrix}.
 \end{aligned}
 \label{eq:potential_matrices}
\end{equation}
The squared frequencies are determined by
\begin{equation}
 \det(V_j-\omega^2 K)=0.
 \label{eq:dispersion_eigenvalue}
\end{equation}

For both propagation directions, the spectrum consists
of two modes: a gapped mode and a gapless mode.
In the long-wavelength limit at fixed $\kappa>0$,
the gapped modes approach the same frequency,
\begin{equation}
 \omega_{+,\parallel}^2
 =\omega_{+,\perp}^2
 =\Omega_{\mathrm{gap}}^2+O(q^2),
 \qquad
 \Omega_{\mathrm{gap}}^2
 =\frac{\kappa v^2}{8f}>0.
 \label{eq:amplitude_gap}
\end{equation}
In contrast, the gapless modes exhibit different
dispersion relations depending on the propagation
direction:
\begin{equation}
 \begin{aligned}
 \omega_{-,\parallel}^2&=q^4+O(q^6),\qquad
 \omega_{-,\perp}^2&=\frac{v^2}{f}q^2+O(q^4).
 \end{aligned}
 \label{eq:anisotropic_dispersion}
\end{equation}
Thus a gapped mode involving both metric and connection
fluctuations coexists with an anisotropic gapless gravitational wave.
The latter carries a physical metric perturbation. For parallel
propagation, the nonzero mixing in Eq.~\eqref{eq:reduced_dispersion}
requires $u\ne0$ for a nontrivial eigenmode at $q\ne0$, and
Eq.~\eqref{eq:linearinvariants} gives $R^{(1)}=-q^2u\ne0$.
This linear curvature perturbation is invariant under APDs because the
background curvature vanishes. Pure Einstein gravity in $(2+1)$
dimensions has no local gravitational wave degrees of
freedom~\cite{carlip2005}; the present theory has different kinetic
terms, gauge symmetry, and field content.



\section{Conclusions}
\label{sec:discussion}

We have investigated how quantum fluctuations affect the
geometry of a $(2+1)$-dimensional gravity theory with
area-preserving diffeomorphism symmetry and an independent
spatial rotation connection. The classical action admits
a continuous family of flat backgrounds with arbitrary
constant spatial contorsion. Although these backgrounds
have the same classical energy, their physical fluctuation
spectra depend on the contorsion. We calculated the
one-loop effective potential by integrating out the
coupled metric and connection fluctuations.

We found that quantum corrections generate a quartic
torsion interaction $Q^2$, with a strictly positive
logarithmic coefficient $C$ throughout the stable two-mode
domain, including $J=0$. This interaction cannot be
removed by a regular local field redefinition and
requires an independent renormalization condition.
Consequently, the classical action $S_0$ without a
torsion potential is not closed under renormalization.

After imposing renormalization conditions, the
Coleman--Weinberg-type effective potential can develop
a nonzero homogeneous minimum with lower energy than
the torsion-free configuration. We derived the conditions
for the existence of this minimum, the formation of a
potential barrier, and the degeneracy of the minima.
These results show that quantum fluctuations can lift
the classical torsional flat direction and favor a
nonzero-torsion background.

We further studied linear fluctuations around the
nonzero-torsion minimum using the classical action
supplemented by the leading one-loop effective potential.
We showed that the quadratic Hamiltonian is positive
definite for every nonzero spatial momentum in the
stable coupling domain. For an explicit analytic family,
the excitation spectrum contains a gapped mode involving
both metric and connection fluctuations and an
anisotropic gapless mode. The gapless mode has quadratic
dispersion parallel to the background contorsion and
linear dispersion perpendicular to it. Thus, the
nonzero-torsion background selected by the effective
potential also exhibits characteristic low-energy
gravitational wave excitations.

An interesting direction for future work is to include
momentum-dependent one-loop corrections and investigate
their effects on the excitation spectrum. Extending the
renormalization-group analysis to other symmetry-allowed
operators and studying possible inhomogeneous
configurations and vacuum transitions would further
clarify the quantum dynamics of torsion in this theory.

\section*{Acknowledgments}
J.\ S. was in part supported by JSPS KAKENHI Grants No. JP23K22491, No. JP24K21548, and No. JP25H02186. M.\ T. was in part supported by the Sumitomo Foundation under Grant for Basic Science Research (Grant No. 2502479).

\appendix
\section{Full six-component kernel}
\label{app:kernel}
This appendix gives the full Hessian used to prove Eq.~\eqref{eq:detfactor}. Let $\nu$ be the Euclidean frequency and take the spatial momentum to be $(q,0)$. In the field basis $\Phi=(u,w,p,s,A,b)^T$, define the row vectors
\begin{align}
 r_X&=(0,\ii\nu,0,0,q^2,0),\\
 r_D&=(-\ii qv_L,-q^2/2-\ii qv_T,\ii q,0,0,0),\\
 r_F&=(0,k_gq^2,0,0,\ii\nu,0).
 \label{eq:rows}
\end{align}
The products $r_X\Phi$, $r_D\Phi$, and $r_F\Phi$ are the Fourier forms of $\dot w-A''$, the linear divergence $D^{(1)}$, and the gauge condition, respectively. A superscript minus on a row or matrix means $(\nu,q)\mapsto(-\nu,-q)$ with $v_L,v_T$ fixed. Collect the remaining terms in a matrix $\mathbb C$. The full Hessian is
\begin{equation}
 \begin{aligned}
 \Kcal_\xi={}2f(r_X^-)^T r_X+G(r_D^-)^T r_D
 +\xi^{-1}(r_F^-)^T r_F+\mathbb C.
 \end{aligned}
 \label{eq:fullkernel}
\end{equation}
The nonzero entries of $\mathbb C$, labelled by field names, are
\begin{equation}
 \begin{aligned}
 C_{uu}&=2f(\nu^2+\alpha q^4),\quad
 C_{ss}=2h_0q^2,\quad C_{bb}=\chi,\quad
 C_{us}=-\ii Jq^3,\quad C_{su}=\ii Jq^3,\\
 C_{ps}&=-2\beta\nu,\qquad C_{sp}=2\beta\nu,\quad
 C_{bs}=2\beta q,\qquad C_{sb}=-2\beta q,\\
 C_{As}&=\beta q^3-2\ii\beta v_Tq^2,\quad
 C_{sA}=-\beta q^3-2\ii\beta v_Tq^2.
 \end{aligned}
 \label{eq:Centries}
\end{equation}
The $v_T$ terms in $C_{As}$ and $C_{sA}$ have the same sign. The kernel obeys $\Kcal_\xi(-\nu,-q)^T=\Kcal_\xi(\nu,q)$; it need not be Hermitian at fixed $(\nu,q)$.

Transform to $(u,P,s,\widehat A,b,w)$ using Eq.~\eqref{eq:gaugeinvariants}. Gaussian integration over each eliminated field is equivalent to taking its Schur complement. First remove $w$, with diagonal entry $D_g^2/(\xi q^4)$, where $D_g=\nu^2+k_gq^4$. Next remove $b$, with entry $\chi$, and then $\widehat A$, with entry $2fq^4$. The remaining $3\times3$ matrix is Eq.~\eqref{eq:physicalkernel}. The product of the three eliminated factors proves Eq.~\eqref{eq:detfactor} for arbitrary positive $k_g$ and $\xi$.

\section{Frequency integrals for the logarithmic coefficient}
\label{app:integrals}
In this appendix only, write $p=p_*>0$, $s=s_*>0$, and $t=t_*=s^2-2p$. Here $p$ and $s$ denote spectral constants throughout this appendix. The positive dispersion coefficients obey
\begin{equation}
 \begin{gathered}
 x^4+tx^2+p^2=(x^2+v_+^2)(x^2+v_-^2),\qquad
 v_+v_-=p,\qquad v_++v_-=s.
 \end{gathered}
 \label{eq:factorpoly}
\end{equation}
Using partial fractions and $\int_{-\infty}^{\infty}\dd x/[2\pi(x^2+a^2)]=1/(2a)$ for $a>0$ gives
\begin{equation}
 \begin{aligned}
 I_{1,0}=\int_{-\infty}^{\infty}\frac{\dd x}{2\pi}
 \frac1{x^4+tx^2+p^2}
 =\frac1{2ps}.
 \end{aligned}
 \label{eq:I10}
\end{equation}
The result remains finite when the two dispersion coefficients coincide. To obtain the higher integrals, define
\begin{equation}
 I_{n,m}=\int_{-\infty}^{\infty}\frac{\dd x}{2\pi}
             \frac{x^{2m}}{(x^4+tx^2+p^2)^n}.
 \label{eq:Inm}
\end{equation}
Here $n$ is a positive integer and $m$ is a nonnegative integer, with $4n-2m>1$ so the frequency integral converges. Differentiating at fixed $p^2$ or fixed $t$ gives
\begin{equation}
 \begin{aligned}
 I_{n+1,m+1}=-\frac1n\partial_t I_{n,m},\qquad
 I_{n+1,m}=-\frac1n\partial_{p^2}I_{n,m}.
 \end{aligned}
 \label{eq:recurrences}
\end{equation}
Since $s^2=t+2p$, the chain rule gives
\begin{equation}
 \begin{aligned}
 \partial_t\big|_{p^2} =\frac1{2s}\partial_s,\qquad
 \partial_{p^2}\big|_t =\frac1{2p}
 \left(\partial_p+\frac1s\partial_s\right).
 \end{aligned}
 \label{eq:chainrule}
\end{equation}
On the right-hand side, $\partial_p$ and $\partial_s$ hold the other variable fixed. Repeated differentiation gives
\begin{equation}
 \begin{aligned}
 I_{2,0}&=\frac{p+s^2}{4p^3s^3},\qquad I_{2,1}=\frac1{4ps^3},\qquad
 I_{2,2}=\frac1{4s^3},\\ 
 I_{3,1}&=\frac{3p+s^2}{16p^3s^5},\qquad
 I_{3,2} =\frac3{16ps^5},\qquad I_{4,2}=\frac{5p+s^2}{32p^3s^7}.
 \end{aligned}
 \label{eq:integraltable}
\end{equation}
To apply these integrals to the potential, the factor identities give
\begin{equation}
 d_+^2+d_-^2
 =2\mathfrak a^2+4\mathfrak a\mathfrak b^2+\mathfrak b^4.
\end{equation}
Define the angular average by $\langle\cdot\rangle_\theta=(2\pi)^{-1}\int_0^{2\pi}\dd\theta\,(\cdot)$. Then
\begin{equation}
 \begin{gathered}
 \langle\sin^2\theta\rangle_\theta
 =\langle\cos^2\theta\rangle_\theta=\frac12,\qquad
 \langle\sin^4\theta\rangle_\theta
 =\langle\cos^4\theta\rangle_\theta=\frac38,\qquad
 \langle\sin^2\theta\cos^2\theta\rangle_\theta=\frac18 \ .
 \end{gathered}
\end{equation}
Using these averages in Eq.~\eqref{eq:Cdefinition} yields
\begin{equation}
 \begin{aligned}
 \pi C={}\frac{a_*^2}{2}I_{2,2}
 +\frac{a_*b_*}{2}I_{2,1}
 +\frac{3b_*^2}{16}I_{2,0}
 +\frac{a_*c_*^2}{2}I_{3,2}
 +\frac{b_*c_*^2}{8}I_{3,1}
 +\frac{3c_*^4}{32}I_{4,2} \ .
 \end{aligned}
 \label{eq:Cfromintegrals}
\end{equation}
Substituting Eq.~\eqref{eq:integraltable}
gives the general expression for $C$.
For the analytic coupling family considered in Sec.~\ref{sec:analyticfamily},
we have $p=1$, $s=2$, $a_*=b_*=1/f$, and $c_*=0$,
which reproduces Eq.~\eqref{eq:familyC}.


\begingroup
\setlength{\bibsep}{2pt}
\def\Eprint#1#2{\href{#1}{#2}\ignorespaces}
\bibliographystyle{apsrev4-2}
\bibliography{references}
\endgroup

\end{document}